\documentclass{article}

\usepackage{amsmath, amsthm, amssymb}
\usepackage{mathtools}
\usepackage{aliascnt}
\usepackage{hyperref}

\usepackage{orcidlink}

\usepackage[margin=1.4in]{geometry}

\usepackage[sorting=none, url=false, isbn=false]{biblatex}
\DeclareMathOperator{\diff}{d \!}
\newcommand{\defeq}{\coloneqq}

\providecommand{\od}[3][]{\ensuremath{
\ifinner
\tfrac{\diff{^{#1}}#2}{\diff{{#3}^{#1}}}
\else
\dfrac{\diff{^{#1}}#2}{\diff{{#3}^{#1}}}
\fi
}}

\providecommand{\dod}[3][]{\ensuremath{\mathinner{
\dfrac{\diff{^{#1}}#2}{\diff{{#3}^{#1}}}
}}}

\DeclarePairedDelimiter\norm{\lVert}{\rVert}

\DeclarePairedDelimiter\floor{\lfloor}{\rfloor}
\DeclarePairedDelimiter\comtor{[}{]}
\DeclareMathOperator\spec{\sigma}

\let\ket\undefined

\DeclarePairedDelimiter\ket{|}{\rangle}

\DeclarePairedDelimiterX{\braketinner}[3]{\langle}{\rangle}{
  #1 \,\delimsize\vert\, #2 \,\delimsize\vert\, #3
}
\DeclarePairedDelimiterX{\innerprod}[2]{\langle}{\rangle}{
  #1 \,\delimsize\vert\, #2
}
\newcommand{\braket}[3][]{%
  \if\relax\detokenize{#1}\relax
    \innerprod{#2}{#3}
  \else
    \braketinner{#2}{#1}{#3}
  \fi
}
\DeclarePairedDelimiterX{\ketbrainner}[2]{\lvert}{\rvert}{
  #1 \delimsize\rangle\delimsize\langle #2
}
\DeclareRobustCommand{\ketbra}[2][]{%
  \if\relax\detokenize{#1}\relax
    \ketbrainner{#2}{#2}%
  \else
    \ketbrainner{#1}{#2}%
  \fi
}

\newcommand{\N}{\mathbb{N}}

\newtheorem{theorem}{Theorem}
\newtheorem{corollary}{Corollary}[theorem]

\newaliascnt{lemma}{theorem}
\newtheorem{lemma}[lemma]{Lemma}
\aliascntresetthe{lemma}

\newaliascnt{proposition}{theorem}
\newtheorem{proposition}[proposition]{Proposition}
\aliascntresetthe{proposition}

\newtheorem*{lemma*}{Lemma}

\usepackage{cancel}

\title{An $O\big(g^{-2}\log(g^{-1})\big)$ bound on the time complexity of adiabatic ground-state tracking}
\author{Joseph Cunningham \orcidlink{0009-0003-3190-5443}\footnote{IRIF, CNRS, Université Paris Cité, France}}
\date{}

\begin{document}
\maketitle

\begin{abstract}
Adiabatic quantum computing transforms a ground state of a Hamiltonian $H_0$ into a ground state of a Hamiltonian $H_1$ by transporting it along an interpolating path of ground states of Hamiltonians $H(s)$, for $s \in [0,1]$. The time required to do this depends essentially on  $g$, the gap between the ground energy and the rest of the spectrum. It is generally thought that the time complexity should scale as $O(1/g^2)$ and indeed there exists a proof of an $O\big(1/g^2\log(g^{-1})^{\alpha}\big)$ bound on the time complexity for Gevrey class paths of Hamiltonians, but only under the additional assumption that all derivatives of $H(s)$ vanish at $s=0$ and $s=1$, which excludes nonconstant analytic paths, such as linear interpolations. The standard bound that applies in these cases is $O(1/g^3)$.

This paper presents an $O(1/g^{5/2})$ bound for twice continuously differentiable paths and an $O\big(1/g^2\log(g^{-1})^{\alpha}\big)$ bound for Gevrey class paths of Hamiltonians, without the assumption that all the derivatives vanish at the endpoints, but with the additional assumption that the eigenstate of interest is in the ground space. In particular, for analytic paths ($\alpha=1$), including linear interpolations, the
bound is $O\bigl(g^{-2}\log(1/g)\bigr)$.
\end{abstract}

\section{Introduction}

Adiabatic quantum computing (AQC) is an alternative to the standard circuit model of quantum computation. In this model a quantum system is initialised in the ground state of some initial Hamiltonian $H_0$ and the aim is to prepare the ground state of some final Hamiltonian $H_1$. We may think of $H_1$ as encoding some problem for which its ground state is the solution, e.g.\ some satisfiability problem.

The strategy of AQC, proposed by \cite{farhiAQC}, is to pick some path of Hamiltonians $H(s)$, with $H(0) = H_0$ and $H(1) = H_1$, and let the system evolve for a time $T$ according to the time-dependent Schrödinger equation
\begin{equation}
i\dod{\ket{\psi(t)}}{t} = H(t/T)\ket{\psi(t)}. \label{eq:schrodinger}
\end{equation}
In particular the linear interpolation $H(s) = (1-s)H_0 + sH_1$ is often a convenient choice.

The state $\ket{\psi(0)}$ is a ground state of $H_0$. Under certain assumptions, taking $T$ large enough will make $\ket{\psi(T)}$ be arbitrarily close to a ground state of $H_1$. This is known as the adiabatic theorem. The aim of this paper is to quantify how large $T$ has to be.
To be more exact, let $P(s)$ be the ground state projector of $H(s)$. Then the question is how large should $T$ be to make sure the infidelity $1 - \braket[P(1)]{\psi(T)}{\psi(T)}$ is less than some threshold $\epsilon > 0$. This sufficient runtime is given in terms of upper bounds on the norm of the derivatives of $H(s)$ and a lower bound $g> 0$ on the spectral gap of $H(s)$. In other words, $g$ is a number such that the difference between the the ground energy of $H(s)$ and the rest of the spectrum is greater than or equal to $g$ for all $s \in [0,1]$.

The purpose of this paper is to prove the following two adiabatic theorems. The first only requires $H(s)$ be twice continuously differentiable (in a norm sense). The second requires $H(s)$ be infinitely differentiable and the norms of the derivatives are bounded in some way. All derivatives in this paper, apart from the one in \eqref{eq:schrodinger}, are with respect to the parameter $s$, not the time $t$.

\begin{theorem} \label{th:twiceDifferentiableTheorem}
Let $H(s)$ be a twice continuously differentiable path of Hamiltonians and $F = \braket[P(1)]{\psi(T)}{\psi(T)}$ the fidelity at $s=1$. Let $g > 0$ be a lower bound on the spectral gap of $H(s)$, for all $s\in [0,1]$. Then
\begin{align}
 \sqrt{1 - F} &\leq \frac{3}{2T}\frac{\norm{H'}}{g^2}\Big|_{\text{boundary}} +\frac{3}{2T}\int_0^1 \frac{\norm{H''}}{g^2}\diff{s} \nonumber \\
&\qquad+ \frac{3\sqrt{2}}{T}\frac{\max_{s\in[0,1]}\norm{H'}}{g^{5/2}}\sqrt{\norm{H'}\big|_\text{boundary}+\int_0^1\norm{H''}\diff{s}}.
\end{align}
Here $f|_\text{boundary}$ is shorthand for $f(0) + f(1)$.
\end{theorem}
Assuming $\norm{H'}$ and $\norm{H''}$ are bounded by a constant, this theorem says that the adiabatic process can be performed with constant infidelity, so long as $T$ is taken larger than some sufficient runtime that is $O(g^{-5/2})$.

The main result of the paper is the following theorem:

\begin{theorem} \label{th:gapSquaredTheorem}
Suppose $H(s)$ is infinitely differentiable and the derivatives of $H(s)$ satisfy the following bound
\begin{equation}
\norm[\Big]{\dod[k+1]{H}{s}} \leq Ch^k(k!)^\alpha \qquad \forall k \in \N,
\end{equation}
for some $h\geq 0$ and $C,\alpha \geq 1$. Take $0 < \epsilon \leq 1$ and let $0 < g \leq 2$ be a lower bound on the spectral gap of $H(s)$, for all $s\in [0,1]$. Then $1-F \leq \epsilon$ so long as
\begin{equation} \label{eq:Tbound}
T\geq 128(2+h)C^2\frac{1}{g^2}\max\bigg\{\big(2\sqrt{\epsilon}\big)^{-1}, \bigg(\log_2\Big(\frac{8C}{g\sqrt{\epsilon}}\Big)+2\bigg)^\alpha\bigg\}
\end{equation}
\end{theorem}
In this case the sufficient runtime is $O(1/g^2\log(g^{-1})^\alpha)$, assuming $C,h, \alpha$ constant. 

\subsection{Comparison with previous work}
Adiabatic theorems are a well-studied topic in physics. They are important for perturbative analysis, scattering theory and are related to semiclassical analysis. In a physics setting we usually have a fixed time-dependent Hamiltonian and are interested in some behaviour as $T\to \infty$. The setting here is somewhat different: we are only interested in a bound on the infidelity, but this bound should hold uniformly for all Hamiltonians. In other words, it is not enough to show that, say, the infidelity is $O(1/T)$ for any suitable time-dependent Hamiltonian, since the constants may depend on the Hamiltonian. 

The basic results in this area are supplied by \cite{jansenAdiabaticTheorem}, which adapted methods of \cite{Avron1987} to give a statement of the adiabatic theorem with no implicitly Hamiltonian-dependent terms left in the bound. A version of this result can be stated as follows:

\begin{theorem}[Adapted from \cite{jansenAdiabaticTheorem}] \label{adiabaticTheoremBoundedSingleEigenvalue}
Let $H(s)$ be a twice continuously differentiable path of Hamiltonians and $F = \braket[P(1)]{\psi(T)}{\psi(T)}$ the fidelity at $s=1$. Let $g_l(s)$ be a strictly positive function that lower bounds the spectral gap of $H(s)$, for all $s\in [0,1]$. Then
\begin{equation}
  \sqrt{1 - F} \leq \frac{1}{T}\frac{\norm{H'}}{g_l^2}\Big|_{\text{boundary}} +\frac{1}{T}\int_0^1 \Big(\frac{\norm{H''}}{g_l^2} + 7\frac{\norm{H'}^2}{g_l^3}\Big)\diff{s}.
\end{equation}
Here $f|_\text{boundary}$ is shorthand for $f(0) + f(1)$.
\end{theorem}
The notation $g_l$ is supposed to convey that it is a local bound on the spectral gap. The symbol $g$ is reserved for a global bound on the spectral gap. It should be noted that an additional assumption has been made in this statement, compared to the original: this statement only gives a bound on the infidelity when tracking the ground eigenspace, which is assumed to correspond with an isolated point in the spectrum. The original statement is not restricted to the ground eigenspace, indeed it allows for multiple eigenspaces to be tracked simultaneously, so long as their eigenvalues are adjacent and there is a gap with the rest of the spectrum. The additional assumption is imposed here, because it allows us to compare with the results in this paper, that require this assumption. Note, however, that the ground eigenspace may be degenerate.

Since usually the derivatives of $H(s)$ are bounded in some way (for linear interpolations this translates to assuming $\norm{H_1-H_0}$ is bounded) and the integral can be bounded by the maximum of its integrand, we can view \autoref{adiabaticTheoremBoundedSingleEigenvalue} as saying the following: if we want the infidelity to be bounded by some constant, then the time $T$ required is $O(g^{-3})$.

There has, however, long been the expectation that the time complexity should be $O(g^{-2})$, rather than $O(g^{-3})$. In $2$-dimensional systems this is suggested by the Dykhne formula, and the special case of Landau-Zener transitions, although these results are in a scattering setting rather than in a finite-time interpolation setting. For a detailed account, see \cite{Sinitsyn2026}. This is also the time complexity originally reported in \cite{farhiAQC}, but this is known to not be a fully rigorous result. In particular, it was claimed that the time complexity has a bound that is $O(\norm{H'}/g^2)$, which is known to be incorrect and Rabi oscillation gives a counterexample, see \cite{Marzlin_2004} as well as \cite{thesisCunningham} for a more detailed exposition. 

In certain cases \autoref{adiabaticTheoremBoundedSingleEigenvalue} can actually give a bound that is $O(g^{-2})$: whenever $\int_0^1 g_l^{-3}\diff{s} = O(g^{-2})$. This holds in certain important cases, see \cite{Braida_2025, han2026boundsadiabaticpathgeometry}, but does not seem to hold generically.

The closest result to an $O(g^{-2})$ bound I know is the following:
\begin{theorem}[Adapted from \cite{thesisAn}] \label{adiabaticTheoremAn}
Suppose $H(s)$ is infinitely differentiable and the derivatives of $H(s)$ satisfy the following bound
\begin{equation}
\norm[\Big]{\dod[k+1]{H}{s}} \leq Ch^k(k!)^\alpha
\end{equation}
for some $h\geq 0$ and $C,\alpha \geq 1$. Suppose in addition that
\begin{equation}
\dod[k]{H}{s}(0) = 0 = \dod[k]{H}{s}(1)
\end{equation}
for all $k\geq 1$. Take $\epsilon > 0$ and let $0 < g \leq 2$ be a lower bound on the spectral gap of $H(s)$, for all $s\in [0,1]$. Then $1-F \leq \epsilon$ so long as
\begin{equation}
T \geq \frac{K}{g^2}\bigg(\log\Big(2+\frac{1}{g\sqrt{\epsilon}}\Big)\bigg)^\alpha,
\end{equation}
for some constant $K$ that depends only on $C,h,\alpha$.
\end{theorem}
There is a similar earlier result in \cite{Elgart_2012} that contains extra log factors.

Note that the case $\alpha = 1$ is fairly trivial: this is equivalent to requiring the path $H(s)$ to be analytic and the only analytic functions whose derivatives vanish at the endpoints are constants. Note also that the simple linear interpolation $H(s) = (1-s)H_0 + sH_1$ does not satisfy the assumptions of this theorem.

At fixed accuracy, we recover the same gap dependence without assuming that all derivatives vanish at the endpoints, thereby including all gapped analytic paths ($\alpha=1$). The price we pay is that the result applies only to the ground eigenspace, whereas the result of \cite{thesisAn} applies to the eigenspace of any isolated eigenvalue.

\subsection{Setting, notation, and tools} \label{sec:tools}
It is convenient to perform a change of variables in \eqref{eq:schrodinger}, rewriting the equation in terms of $s = t/T$. This gives
\begin{equation}
\dod{\ket{\psi(s)}}{s} = -iTH(s)\ket{\psi(s)}. \label{eq:schrodinger2}
\end{equation}

The Hamiltonian $H(s)$ is assumed to be bounded for all $s\in [0,1]$ and this path is assumed to be at least twice continuously differentiable in a norm sense. There is, however, no essential difficulty in extending the arguments to the setting where the $H(s)$ are unbounded, but the derivatives (now in the strong sense) are bounded operators.

Throughout the paper, $\lambda(s)$ will be used to denote the smallest element of the spectrum of $H(s)$. It is assumed to be separated from the rest of the spectrum by at least $g> 0$. The orthogonal projector on the eigenspace associated with $\lambda(s)$ is denoted $P(s)$ and set $Q(s) = 1 - P(s)$.

An operator $A(s)$ is said to generate $V(s)$ if $V(s)$ satisfies the (non-autonomous) Cauchy equation $\od{V(s)}{s} = A(s)V(s)$ with initial condition $V(0) = 1$. In particular, the symbol $U(s)$ is reserved for the unitary generated by $-iTH(s)$. This is the physical evolution of the system governed by the Schrödinger equation \eqref{eq:schrodinger2}. The notation $[A,B]$ is used for the commutator, $[A,B] \defeq AB-BA$.

\subsubsection{The twiddle operation}

For any bounded operator $X$, define the twiddled operator $\widetilde{X}$ by
\begin{equation} \widetilde{X}(s) \defeq \frac{1}{2\pi i}\oint_\Gamma \big(z - H(s)\big)^{-1}X\big(z - H(s)\big)^{-1} \diff{z}, \label{eq:twiddleOperatorDefinition} \end{equation}
where $\Gamma$ is a simple closed loop in the complex plane that has $\lambda$ in its interior and the rest of the spectrum of $H(s)$ in its exterior. It has the following important properties:
\begin{proposition}
Let $X$ be a bounded operator. Then
\begin{enumerate}
\item $[H, \widetilde{X}] = [P, X]$;
\item $\norm{\widetilde{X}} \leq \frac{\norm{X}}{g}$;
\item $\widetilde{X}$ is off-diagonal, which means that $\widetilde{X} = P\widetilde{X}Q + Q\widetilde{X}P$.
\end{enumerate}
\end{proposition}

In addition the following norm bounds can be given:
\begin{lemma} \label{twiddleOperatorNormBounds}
The following norm bounds hold:
\begin{enumerate}
\item $\norm{P'} \leq \frac{\norm{H'}}{g}$;
\item $\norm{\widetilde{P''}} \leq \frac{\norm{H''}}{g^2} + 4\frac{\norm{H'}\,\norm{P'}}{g^2}$.
\end{enumerate}
\end{lemma}

For proofs and more information, see \cite{jansenAdiabaticTheorem}. Proofs of the results cited in the following section can also be found here.

\subsubsection{Ideal adiabatic evolution and wave operator}
When computing the fidelity, it will be convenient to compare the physical evolution $U(s)$ to an idealised, perfectly adiabatic evolution $U_A(s)$. 
\begin{proposition} \label{adiabaticEvolution}
Let $U(s)$ be generated by $-iTH(s)$ and $U_A(s)$ by $-iTH(s) + \comtor{P'(s),P(s)}$. Then
\begin{enumerate}
\item $U_A(s)$ is unitary;
\item $U_A(s)P(0) = P(s)U_A(s)$.
\end{enumerate}
\end{proposition}
Note that this implies that $U_A(s)$ maps ground states of $H(0)$ to ground states of $H(s)$.
The infidelity can now be bounded using the wave operator $\Omega \defeq U^*U_A$.

\begin{lemma} \label{infidelityWaveOperatorBound}
Let $\ket{\psi}$ be a unit vector such that $P(0)\ket{\psi} = \ket{\psi}$. Then $\sqrt{1 - F} \leq \norm{P(0)\Omega(1)Q(0)}$.
\end{lemma}

At this point we also note the following expression for the derivative of the wave operator:
\begin{equation}
\Omega' = U^*\big(iTH + [P',P] - iTH\big)U_A = U^*[P',P]U_A.
\end{equation}

Finally, the following technical lemma is fundamental to the results in this paper. It applies to off-diagonal operators $X$ (recall that this means that $X = PXQ+QXP$).
\begin{lemma} \label{offDiagonalIntegrationByPartsLemma}
Let $X$ be an off-diagonal bounded operator that is $s$-dependent and continuously differentiable in norm. Then
\begin{align}
\int_0^1 U^*XU\Omega Q(0)\diff{s} &= \Big[\frac{1}{iT}U^*\widetilde{X}U\Omega Q(0)\Big]_0^1 - \frac{1}{iT}\int_0^1 U^*P'\widetilde{X}U\Omega Q(0)\diff{s} \nonumber\\
&\qquad\qquad - \frac{1}{iT}\int_0^1 U^*\big(\widetilde{X'} - \widetilde{\comtor{H',\widetilde{X}}}\big)U\Omega Q(0)\diff{s}.
\end{align}
\end{lemma}

With these tools it is straightforward to prove \autoref{adiabaticTheoremBoundedSingleEigenvalue}: due to \autoref{infidelityWaveOperatorBound}, it is enough to bound $\norm{P(0)\Omega(1)Q(0)}$. Since $\Omega' = U^*[P',P]U_A$ and $P'$ is off-diagonal, we have
\begin{align}
P(0)\Omega(1)Q(0) &= \int_0^1 P(0)\Omega(s)'Q(0)\diff{s} \label{eq:startFidelityBound} \\
&= P(0)\int_0^1 U^*[P',P]U_A Q(0)\diff{s} \\
&= -P(0)\int_0^1 U^*P'QU_A\diff{s} \\
&= -P(0)\int_0^1 U^*P'U\Omega Q(0)\diff{s} \\
&= \frac{-1}{iT}P(0)\Big[U^*\widetilde{P'}U\Omega Q(0)\Big]_0^1 + \frac{1}{iT}P(0)\int_0^1 U^*P'\widetilde{P'}U\Omega Q(0)\diff{s} \nonumber\\
&\qquad\qquad + \frac{1}{iT}P(0)\int_0^1 U^*\big(\widetilde{P''} - \widetilde{\comtor{H',\widetilde{P'}}}\big)U\Omega Q(0)\diff{s}. \label{eq:endFidelityBound}
\end{align}
Using the triangle inequality to move the norm inside the integral, as well as $\norm{P(0)} \leq 1$ and the norm bounds of \autoref{twiddleOperatorNormBounds} yields \autoref{adiabaticTheoremBoundedSingleEigenvalue}.

\section{Proof of \autoref{th:twiceDifferentiableTheorem}}
Consider the following version of the bound so far:
\begin{lemma} \label{adiabaticTheoremWithProjectorNorms}
Let $H(s)$ be a twice continuously differentiable time-dependent Hamiltonian. Let $U(s)$ be generated by $-iTH$. Then
\begin{equation}
  \sqrt{1 - F} \leq \frac{1}{T}\frac{\norm{H'}}{g^2}\Big|_\text{boundary} +\frac{1}{T}\int_0^1 \Big(\frac{\norm{H''}}{g^2} + \frac{\norm{P'}^2}{g} + 6\frac{\norm{H'}\,\norm{P'}}{g^2}\Big)\diff{s}.
\end{equation}
\end{lemma}
\begin{proof}
This follows from equations \eqref{eq:startFidelityBound} - \eqref{eq:endFidelityBound} and the norm bounds of \autoref{twiddleOperatorNormBounds}.
\end{proof}

In order to improve on \autoref{adiabaticTheoremBoundedSingleEigenvalue}, a tighter bound is given on the integrals than just the maximum of the integrand. For this tighter bound to hold it is important that $P(s)$ is the projector on the ground space, not on any other eigenspace. The following lemma is not only the extra ingredient necessary to prove \autoref{th:twiceDifferentiableTheorem}, it is also crucial for establishing the bound on the asymptotic series in the proof of \autoref{th:gapSquaredTheorem}.

\begin{lemma} \label{projectorIntergralOrderReduction}
Suppose $H(s)$ is twice continuously differentiable, with ground energy $\lambda(s)$ and the distance between $\lambda(s)$ and the rest of the spectrum is at least $g>0$. Let $P(s)$ be the orthogonal projector on the eigenspace associated with $\lambda(s)$. Then
\begin{equation}
\int_0^1 \norm{P'}^2\diff{s} \leq \frac{1}{2g}\Big(\norm{H'(0)} + \norm{H'(1)}+\int_0^1\norm{H''}\diff{s}\Big).
\end{equation}
\end{lemma}
This lemma is a generalisation of a result that appeared in \cite{Chiang_2014}.
\begin{proof}
Since $P$ is the eigenprojector, we have $PH = HP$. Taking the derivative of this equation and rearranging gives
\begin{equation}
[P', H] = [H',P]. \label{eq:firstDerivativeEigenrelationCommutator}
\end{equation}
Taking the second derivative $PH = \lambda P$ gives
\begin{equation}
P''H + 2P'H' + PH'' = \lambda''P + 2\lambda'P' + \lambda P''.
\end{equation}
Now multiply this equation on the left and on the right by $P$. Then $PP''HP$ cancels with $\lambda PP''P$ and $PP'P = 0$, so we obtain
\begin{equation}
2PP'H'P = \lambda''P - PH''P.
\end{equation}
Combining this with \eqref{eq:firstDerivativeEigenrelationCommutator} allows us to calculate
\begin{align}
PP'(H-\lambda)P'P &= PP'HP'P - PP'P'HP \\
&= PP'[H, P']P \\
&= -PP'[H', P]P \\
&= -PP'H'P = \frac{PH''P - \lambda''P}{2}.
\end{align}
In the following calculation, the inequality $A \leq B$ means that $B-A$ is a positive (semi-definite) operator. Using the fact that $gQ \leq H-\lambda$, we have
\begin{align}
PP'P'P = PP'QP'P &\leq \frac{1}{g}PP'(H-\lambda)P'P \\
&= \frac{1}{2g}\big(PH''P -\lambda'' P\big) \\
&\leq \frac{P}{2g}\big(\norm{H''} -\lambda''\big),
\end{align}
so $\norm{P'}^2 = \norm{P'P'} \leq \frac{\norm{H''} - \lambda''}{2g}$. Integrating and using the Hellmann-Feynman relation to bound $|\lambda'| \leq \norm{H'}$ gives the result.
\end{proof}
\begin{corollary} \label{projectorIntergralOrderReductionCorollary}
Suppose $H(s)$ is twice continuously differentiable, with ground energy $\lambda(s)$ and the distance between $\lambda(s)$ and the rest of the spectrum is at least $g>0$. Let $P(s)$ be the orthogonal projector on the eigenspace associated with $\lambda(s)$. Then
\begin{equation}
\int_0^1 \norm{P'}\diff{s} \leq \frac{1}{\sqrt{2g}}\sqrt{\norm{H'(0)} + \norm{H'(1)}+\int_0^1\norm{H''}\diff{s}}.
\end{equation}
\end{corollary}
\begin{proof}
This follows from the Cauchy-Schwarz inequality:
\begin{equation}
\int_0^1 \norm{P'}\diff{s} \leq \sqrt{\int_0^1 \norm{P'}^2\diff{s}}\sqrt{\int_0^1 1^2\diff{s}} = \sqrt{\int_0^1 \norm{P'}^2\diff{s}}.
\end{equation}
\end{proof}

Now \autoref{th:twiceDifferentiableTheorem} is proved by inserting \autoref{projectorIntergralOrderReduction} and \autoref{projectorIntergralOrderReductionCorollary} into \autoref{adiabaticTheoremWithProjectorNorms}.

\section{Proof of \autoref{th:gapSquaredTheorem}}

Consider the expression obtained in \eqref{eq:endFidelityBound}. The boundary term term is $O(g^{-2})$, while the integral term is $O(g^{-3})$. The general idea now is to apply \autoref{offDiagonalIntegrationByPartsLemma} iteratively and hope to pull out a factor $g^{-2}$ for every additional factor of $T^{-1}$. Unfortunately this fails because $P'\widetilde{P'}$ is not off-diagonal, so \autoref{offDiagonalIntegrationByPartsLemma} is not applicable. Luckily this term can be bounded by $\frac{1}{gT}\int_0^1\norm{P'}^2\diff{s}$, which is a $O(g^{-2})$ due to \autoref{projectorIntergralOrderReduction}, and thus there is no need to apply \autoref{offDiagonalIntegrationByPartsLemma} to this term.

With this as motivation, define $X_n$ recursively by $X_0 = P'$ and
\begin{equation} \label{eq:recursiveDefinitionX}
  X_{n+1} = \widetilde{X_{n}'} - \widetilde{\comtor{H',\widetilde{X}_n}}.
\end{equation}
Note that $X_n$ is off-diagonal, for all $n\in \N$. This gives the following result.

\begin{proposition} \label{asymptoticExpansion}
For any $N\in \N$,
\begin{equation}
\sqrt{1-F} \leq \sum_{n=0}^N \bigg(\frac{\norm{X_n}}{gT^{n+1}}\bigg|_\text{boundary} + \frac{1}{T^{n+1}}\int_0^1 \frac{\norm{P'}}{g}\norm{X_n}\diff{s}\bigg) + \frac{1}{T^{N+1}}\int_0^1 \norm{X_{N+1}}\diff{s}.
\end{equation}
Here $f|_\text{boundary}$ is shorthand for $f(0) + f(1)$.
\end{proposition}
\begin{proof}
\autoref{infidelityWaveOperatorBound} gives $\sqrt{1-F} \leq \norm[\big]{\int_0^1 U^*X_0U\Omega Q(0)\diff{s}}$. The result is now proved by repeated application of \autoref{offDiagonalIntegrationByPartsLemma}.
\end{proof}

The next step is to bound $\norm{X_n}$. This is quite technical and most of the work is deferred to the appendix. 

\begin{lemma} \label{XnNormBound}
Suppose $H(s)$ is infinitely differentiable and the derivatives of $H(s)$ satisfy the following bound
\begin{equation}
\norm[\Big]{\dod[k+1]{H}{s}} \leq Ch^k(k!)^\alpha
\end{equation}
for some $h\geq 0$ and $C,\alpha \geq 1$. Set $p = \max\{\norm{P'}, 1\}$ and $q = \max\{\frac{2C}{g}, 1\}$. Then
\begin{equation}
\norm{X_n} \leq 2p16^nq^{2n}(2+h)^{n}\big((n+1)!\big)^\alpha. 
\end{equation}
\end{lemma}
Note that $p$ is $s$-dependent, but $q$ is not. Also observe that $p \leq q$.
\begin{proof}
This is a slightly looser, but simpler, version of the bound in \autoref{normBoundXnLemma}, where $m$ has been set to $0$ and the inequality
\begin{equation}
(h+p)(2+h)^{n-1} \leq p(h+1)(2+h)^{n-1} \leq p(2+h)^n
\end{equation}
has been used.
\end{proof}

With this bound, we see that the first two terms in \autoref{asymptoticExpansion} are $O\big((Tg^2)^{-n-1}\big)$, so if we could show that $\frac{1}{T^{N+1}}\int_0^1 \norm{X_{N+1}}\diff{s} \to 0$ as $N\to \infty$, then we would be done. Unfortunately, the bound implied by \autoref{XnNormBound} does not justify this, which motivates us to look for an optimal $N$ that makes the final term small enough.

Set $A\defeq 16q^2(2+h)$, so \autoref{XnNormBound} gives $\norm{X_n} \leq 2pA^n\big((n+1)!\big)^\alpha$. Inserting this into \autoref{asymptoticExpansion} (and using $p, g^{-1}\leq q$ and $p\leq 1+\norm{P'}$) gives
\begin{align}
\sqrt{1-F} &\leq 2q\Big(\frac{A}{T}\Big)^{N+1}\big((N+2)!\big)^\alpha + 2\sum_{n=0}^N \Big(\frac{A}{T}\Big)^n\frac{q}{T}\big((n+1)!\big)^\alpha\Big(2q + \int_0^1\norm{P'}p \diff{s}\Big) \\
&\leq 2q\Big(\frac{A}{T}\Big)^{N+1}\big((N+2)!\big)^\alpha + 2\sum_{n=0}^N \Big(\frac{A}{T}\Big)^n\frac{q}{T}\big((n+1)!\big)^\alpha\Big(3q + \int_0^1\norm{P'}^2 \diff{s}\Big) \\
&\leq 2q\Big(\frac{A}{T}\Big)^{N+1}\big((N+2)!\big)^\alpha + 2\sum_{n=0}^N \Big(\frac{A}{T}\Big)^n\frac{q^2}{T}\big((n+1)!\big)^\alpha\Big(3 + \frac{2+h}{4}\Big) \\
&\leq 2q\Big(\frac{A}{T}\Big)^{N+1}\big((N+2)!\big)^\alpha + 4\sum_{n=0}^N \Big(\frac{A}{T}\Big)^n\frac{(2+h)q^2}{T}\big((n+1)!\big)^\alpha \\
&= 2q\Big(\frac{A}{T}\Big)^{N+1}\big((N+2)!\big)^\alpha + \frac{1}{4}\sum_{n=0}^N \Big(\frac{A}{T}\Big)^{n+1}\big((n+1)!\big)^\alpha, \label{eq:expandedInfidelityBound}
\end{align}
where we have used the order reducing property of \autoref{projectorIntergralOrderReduction}.

Now take $N\defeq \floor[\big]{\log_2\big(\frac{4q}{\sqrt{\epsilon}}\big)}$, so the bound \eqref{eq:Tbound} on $T$ implies $T\geq 2A\max\{(2\sqrt{\epsilon})^{-1}, (N+2)^\alpha\}$. For the first term of \eqref{eq:expandedInfidelityBound}, note that $(N+2)! \leq (N+2)^{N+1}$, so
\begin{align}
2q\Big(\frac{A}{T}\Big)^{N+1}\big((N+2)!\big)^\alpha &\leq 2q\Big(\frac{A(N+2)^\alpha}{T}\Big)^{N+1} \\
&\leq 2q\Big(\frac{1}{2}\Big)^{N+1} \leq \frac{\sqrt{\epsilon}}{2}. \label{eq:errorTermBound}
\end{align}

For the sum term, observe the following bound on the ratio of consecutive terms:
\begin{equation}
\frac{\Big(\frac{A}{T}\Big)^{n+1}\big((n+1)!\big)^\alpha}{\Big(\frac{A}{T}\Big)^{n}(n!)^\alpha} = \frac{A}{T}(n+1)^\alpha \leq \frac{1}{2(N+2)^\alpha}(N+1)^\alpha \leq \frac{1}{2}.
\end{equation}
Combine this with the fact that the first term is just $A/T$ to get
\begin{equation}
\frac{1}{4}\sum_{n=0}^N \Big(\frac{A}{T}\Big)^{n+1}\big((n+1)!\big)^\alpha \leq \frac{1}{4}\frac{A}{T}\sum_{n=0}^N 2^{-n} \leq \frac{\sqrt{\epsilon}}{4}\sum_{n=0}^\infty 2^{-n} \leq \frac{\sqrt{\epsilon}}{2}. \label{eq:sumTermBound}
\end{equation}

Combining \eqref{eq:errorTermBound} and \eqref{eq:sumTermBound} with \eqref{eq:expandedInfidelityBound} gives the theorem.

\section{Conclusion and discussion}

Asymptotically in $g$, \autoref{th:gapSquaredTheorem} is close to being tight. There are many cases known where the time $T$ required to attain fixed infidelity $\epsilon$ is $\Omega(g^{-2})$. It is still an open question whether there are settings where the required runtime scales as $\Omega(g^{-2}\log(g^{-1}))$, but this seems plausible: in a sufficiently high dimensional space many consecutive avoided crossings coupling to distinct subspaces may force the extra logarithmic slowdown.

Another open question is whether a similar result can be obtained for tracking eigenspaces other than the space of ground states.

\autoref{th:gapSquaredTheorem} supplies a bound in terms explicit numerical constants and explicit dependence on the Gevrey parameters $C,h,\alpha$, but it is not expected to be tight in these constants and parameters.

\paragraph{Acknowledgements}

This work was supported by the Maison du Quantique de Nouvelle-Aquitaine ``HybQuant'', as part of the HQI initiative and France 2030, under the French National Research Agency (ANR) grant ANR-22-PNCQ-0002, as well as by the QUOPS project (ANR-22-CE47-0003-01).

\printbibliography

@misc{farhiAQC,
      title={Quantum Computation by Adiabatic Evolution}, 
      author={Edward Farhi and Jeffrey Goldstone and Sam Gutmann and Michael Sipser},
      year={2000},
      eprint={quant-ph/0001106},
      archivePrefix={arXiv},
      primaryClass={quant-ph}
}

@article{jansenAdiabaticTheorem,
   title={Bounds for the adiabatic approximation with applications to quantum computation},
   volume={48},
   ISSN={1089-7658},
   url={http://dx.doi.org/10.1063/1.2798382},
   DOI={10.1063/1.2798382},
   number={10},
   journal={Journal of Mathematical Physics},
   publisher={AIP Publishing},
   author={Jansen, Sabine and Ruskai, Mary-Beth and Seiler, Ruedi},
   year={2007},
   month=oct}

@article{Avron1987,
  title = {Adiabatic theorems and applications to the quantum hall effect},
  volume = {110},
  ISSN = {1432-0916},
  url = {http://dx.doi.org/10.1007/BF01209015},
  DOI = {10.1007/bf01209015},
  number = {1},
  journal = {Communications in Mathematical Physics},
  publisher = {Springer Science and Business Media LLC},
  author = {Avron,  Joseph E. and Seiler,  Ruedi and Yaffe,  Laurence G.},
  year = {1987},
  month = Mar,
  pages = {33–49}
}

@book{Sinitsyn2026,
  title = {Quasi-Adiabatic Effects: Introduction to Geometric Phases and Landau-Zener Transitions},
  ISBN = {9780198988021},
  url = {http://dx.doi.org/10.1093/oso/9780198988007.001.0001},
  DOI = {10.1093/oso/9780198988007.001.0001},
  publisher = {Oxford University PressOxford},
  author = {Sinitsyn,  Nikolai and Pokrovsky,  Valery},
  year = {2026},
  month = Feb 
}

@article{Marzlin_2004,
   title={Inconsistency in the Application of the Adiabatic Theorem},
   volume={93},
   ISSN={1079-7114},
   url={http://dx.doi.org/10.1103/PhysRevLett.93.160408},
   DOI={10.1103/physrevlett.93.160408},
   number={16},
   journal={Physical Review Letters},
   publisher={American Physical Society (APS)},
   author={Marzlin, Karl-Peter and Sanders, Barry C.},
   year={2004},
   month=Oct }

@misc{han2026boundsadiabaticpathgeometry,
      title={Bounds on adiabatic path geometry from the width class of the gap profile}, 
      author={Mancheon Han and Sangkook Choi},
      year={2026},
      eprint={2609.39286},
      archivePrefix={arXiv},
      primaryClass={quant-ph},
      url={https://arxiv.org/abs/2609.39286}, 
}

@article{Braida_2025,
   title={Unstructured Adiabatic Quantum Optimization: Optimality with Limitations},
   volume={9},
   ISSN={2521-327X},
   url={http://dx.doi.org/10.22331/q-2025-07-11-1790},
   DOI={10.22331/q-2025-07-11-1790},
   journal={Quantum},
   publisher={Verein zur Forderung des Open Access Publizierens in den Quantenwissenschaften},
   author={Braida, Arthur and Chakraborty, Shantanav and Chaudhuri, Alapan and Cunningham, Joseph and Menavlikar, Rutvij and Novo, Leonardo and Roland, Jérémie},
   year={2025},
   month=Jul, pages={1790} }

@article{Elgart_2012,
   title={A note on the switching adiabatic theorem},
   volume={53},
   ISSN={1089-7658},
   url={http://dx.doi.org/10.1063/1.4748968},
   DOI={10.1063/1.4748968},
   number={10},
   journal={Journal of Mathematical Physics},
   publisher={AIP Publishing},
   author={Elgart, Alexander and Hagedorn, George A.},
   year={2012},
   month=Sep}

@phdthesis{thesisCunningham,
  title        = {Alternative adiabatic quantum algorithms with algorithmic applications},
  author       = {Cunningham, Joseph},
  year         = 2025,
  school       = {Université libre de Bruxelles, Ecole polytechnique de Bruxelles},
  type         = {Doctoral dissertation},
  note         = {Available at \url{http://hdl.handle.net/2013/ULB-DIPOT:oai:dipot.ulb.ac.be:2013/395432}}
}

@phdthesis{thesisAn,
  title        = {Simulating Many-body Quantum Dynamics on Classical and Quantum Computers},
  author       = {An, Dong},
  year         = 2021,
  school       = {UC Berkeley},
  type         = {Doctoral dissertation},
  note         = {ProQuest ID: An\_berkeley\_0028E\_20816. Merritt ID: ark:/13030/m5w48w0m. Retrieved from \url{https://escholarship.org/uc/item/8h70p30t}}
}

@article{Chiang_2014,
   title={Improved bounds for eigenpath traversal},
   volume={89},
   ISSN={1094-1622},
   url={http://dx.doi.org/10.1103/PhysRevA.89.012314},
   DOI={10.1103/physreva.89.012314},
   number={1},
   journal={Physical Review A},
   publisher={American Physical Society (APS)},
   author={Chiang, Hao-Tien and Xu, Guanglei and Somma, Rolando D.},
   year={2014},
   month=Jan }

\appendix

\section{Proof of the bound on $X_n$}
In this appendix the notation $f^{(n)}$ is used to mean $\od[n]{f}{s}$.

We first bound the derivatives of the resolvent $R_H(z) \defeq (z-H)^{-1}$.

\begin{lemma}
For all $n\geq 1$,
\begin{equation}
R_H(z)^{(n)} = \sum_{k=0}^{n-1}\binom{n}{k}R_H(z)^{(k)}H^{(n-k)}R_H(z)
\end{equation}
\end{lemma}
\begin{proof}
We take the $n^\text{th}$ derivative of $1 = R_H(z)(z-H)$ and use the generalised Leibniz rule to calculate
\begin{equation}
0 = \sum_{k=0}^n \binom{n}{k}R_H(z)^{(k)}(z - H)^{(n-k)} = R_H(z)^{(n)}(z - H) - \sum_{k=0}^{n-1} \binom{n}{k}R_H(z)^{(k)}H^{(n-k)}.
\end{equation}
Multiplying by $R_H(z)$ on the right gives the result.
\end{proof}

\begin{lemma}
Take $n \geq 0$ and suppose $\norm{H^{(k+1)}} \leq Ch^k(k!)^\alpha$ for all $k\leq n$ and $z\notin \spec(H)$.
Then
\begin{equation}
  \norm{R_H(z)^{(n)}} \leq \norm{R_H(z)} \big(h + C\norm{R_H(z)}\big)^{n}(n!)^\alpha.
\end{equation}
\end{lemma}
\begin{proof}
This is proved by induction on $n$. The base case is immediate. For the induction step, calculate
\begin{align}
\norm{R_H(z)^{(n)}} &\leq \norm{R_H(z)}\sum_{k=0}^{n-1}\frac{n!}{k!(n-k)!}\norm{R_H(z)^{(k)}}\norm{H^{(n-k)}} \\
&\leq \norm{R_H(z)}\sum_{k=0}^{n-1}\Big(\frac{n!}{k!(n-k)!}\Big)^\alpha\norm{R_H(z)^{(k)}}\norm{H^{(n-k)}} \\
&\leq \norm{R_H(z)}\sum_{k=0}^{n-1}\frac{(n!)^\alpha}{(n-k)^\alpha}\norm{R_H(z)}\big(h + C\norm{R_H(z)}\big)^{k}Ch^{n-k-1} \\
&\leq \norm{R_H(z)}(n!)^\alpha C\norm{R_H(z)}\sum_{k=0}^{n-1}\big(h + C\norm{R_H(z)}\big)^{k}h^{n-k-1} \\
&\leq \norm{R_H(z)}(n!)^\alpha\Big(\big(h + C\norm{R_H(z)}\big)^{n} - h^{n}\Big) \\
&\leq \norm{R_H(z)}\big(h + C\norm{R_H(z)}\big)^{n}(n!)^\alpha,
\end{align}
where we have used the algebraic identity $x^n-y^n = (x-y)\sum_{k=0}^{n-1}x^ky^{n-1-k}$.
\end{proof}
\begin{corollary} \label{normBoundPowersOfProjector}
Suppose $\norm{H^{(k+1)}} \leq Ch^k(k!)^\alpha$ for all $k\leq n$ and $P$ projects on $\{\lambda\}$. Then
\begin{equation}
\norm{P^{(n)}} \leq \Big(h + \frac{2C}{g}\Big)^n(n!)^\alpha.
\end{equation}
\end{corollary}
\begin{proof}
We have $P = \frac{1}{2\pi i}\oint_\Gamma R_H(z) \diff{z}$, where $\Gamma$ is the circle of radius $g/2$ centered at $\lambda$. Then
\begin{align}
\norm{P^{(n)}} &\leq  \frac{1}{2\pi} \oint_\Gamma \norm{R_H(z)^{(n)}} |\diff{z}| \\
&\leq  \cancel{\frac{2\pi}{2\pi}} \frac{g}{2}\frac{2}{g}\Big(h + \frac{2C}{g}\Big)^n(n!)^\alpha \\
&= \Big(h + \frac{2C}{g}\Big)^n(n!)^\alpha.
\end{align}
\end{proof}

\begin{lemma} \label{blocksOfDerivativesOfProjectorLemma}
For $n \geq 1$,
\begin{align*}
PP^{(n)}P &= -P\sum_{k=1}^{n-1} \binom{n}{k}P^{(k)}P^{(n-k)}P \\
QP^{(n)}Q &= Q\sum_{k=1}^{n-1} \binom{n}{k}P^{(k)}P^{(n-k)}Q \\
PP^{(n)}Q &= P\sum_{k=1}^{n} \binom{n}{k}[H^{(k)}, P^{(n-k)}](H-\lambda)^+.
\end{align*}
\end{lemma}
\begin{proof}
Since $P = PP$, we use the generalised Leibniz formula to calculate
\begin{align*}
P^{(n)} &= \sum_{k=0}^{n} \binom{n}{k}P^{(k)}P^{(n-k)} \\
&= PP^{(n)} + P^{(n)}P + \sum_{k=1}^{n-1} \binom{n}{k}P^{(k)}P^{(n-k)}.
\end{align*}
Multiplying on the left and right by $P$ gives the first result. Multiplying by $Q$ gives the second.

For the third, we use the generalised Leibniz rule to take the $n^\text{th}$ derivative of $[H,P] = 0$:
\begin{equation}
0 = \sum_{k=0}^{n} \binom{n}{k}[H^{(k)}, P^{(n-k)}] = [H, P^{(n)}] + \sum_{k=1}^{n} \binom{n}{k}[H^{(k)}, P^{(n-k)}].
\end{equation}
Now $P[H, P^{(n)}]Q = -PP^{(n)}Q(H-\lambda)$, so we can multiply by $(H-\lambda)^+$ to get the result.
\end{proof}

\begin{lemma}
Take $n \geq 2$. Suppose $\norm{H^{(k+1)}} \leq Ch^k(k!)^\alpha$ for all $k\leq n$. Set $p = \max\{\norm{P'}, 1\}$, $q = \max\{\frac{2C}{g}, 1\}$ and $B = p + q(1+h)$. Then
\begin{align*}
\norm{PP^{(n)}P} &\leq C_{n-1}p^2B^{n-2}(n!)^\alpha \\
\norm{QP^{(n)}Q} &\leq C_{n-1}p^2B^{n-2}(n!)^\alpha \\
\norm{PP^{(n)}Q} &\leq C_{n-1}q(h+p)B^{n-2}(n!)^\alpha.
\end{align*}
Where $C_{n-1} \defeq \frac{1}{2n-1}\binom{2n-1}{n}$ are the Catalan numbers. This implies
\begin{equation}
\norm{P^{(n)}} \leq 2C_{n-1}q(h+p)B^{n-2}(n!)^\alpha.
\end{equation}
\end{lemma}
\begin{proof}
This is proved by induction on $n$. The base case $n=2$ follows from
\begin{equation}
P'' = \widetilde{H''} + 2(Q-P)\Big((P')^2 + \widetilde{[H', P']}\Big).
\end{equation}
Next, \autoref{blocksOfDerivativesOfProjectorLemma} gives
\begin{align*}
\norm{PP^{(n)}P} &\leq \sum^{n-1}_{k=1}\binom{n}{k}\Big(\norm{PP^{(k)}P}\,\norm{PP^{(n-k)}P} + \norm{PP^{(k)}Q}\,\norm{QP^{(n-k)}P}\Big) \\
&\leq 2n\Big(\cancel{\norm{PP'P}}\norm{PP^{(n-1)}P}+ \norm{PP'Q}\norm{QP^{(n-1)}P}\Big) \\
&\qquad+ \sum^{n-2}_{k=2}C_{k-1}C_{n-k-1}\Big(p^4 + q^2(h+p)^2\Big)B^{n-4}(n!)^\alpha \\
&\leq 2C_{n-2}q(h+p)pB^{n-3}(n!)^\alpha + \big( C_{n-1}-2C_{n-2}\big)\Big(p^4 + q^2(h+p)^2\Big)B^{n-4}(n!)^\alpha,
\end{align*}
where we have used
\begin{equation}
\sum^{n-2}_{k=2}C_{k-1}C_{n-k-1} = \sum^{n-3}_{k=1}C_{k}C_{n-2-k} = \sum^{n-2}_{k=0}C_{k}C_{n-2-k} - 2C_{n-2} = C_{n-1}-2C_{n-2},
\end{equation}
from $\sum_{k=0}^{n-1}C_kC_{n-1-k} = C_n$.

We would like to replace $2C_{n-2}$ with $C_{n-1}$. Since $2C_{n-2} \leq C_{n-1}$, we need to show that the sum of all terms with $2C_{n-2}$ as a factor is positive. Collecting these terms gives
\begin{equation}
2C_{n-2}\Big(q(h+p)pB- p^4 - q^2(h+p)^2 \Big)B^{n-4}(n!)^\alpha,
\end{equation}
so we need to show that $q(h+p)pB- p^4 - q^2(h+p)^2$ is positive. Expanding out the $B$ factor and observing that $p \leq q$, gives
\begin{align*}
q(h+p)pB &= q^2(h+p)p(1+h) + q(h+p)p^2 \\
&= q^2(h+p)(p+ph) + qp^3 + hqp^2 \\
&\geq q^2(h+p)^2 + qp^3 \geq q^2(h+p)^2 + p^4.
\end{align*}
Since we may replace $2C_{n-2}$ with $C_{n-1}$, the bound becomes
\begin{align*}
\norm{PP^{(n)}P} &\leq C_{n-1}q(h+p)pB^{n-3}(n!)^\alpha \\
&\leq C_{n-1}p^2\big(q(1+h)\big)B^{n-3}(n!)^\alpha \\
&\leq C_{n-1}p^2\big(p+q(1+h)\big)B^{n-3}(n!)^\alpha = C_{n-1}p^2B^{n-2}(n!)^\alpha.
\end{align*}

We bound the off-diagonal terms as follows:
\begin{align*}
\norm{PP^{(n)}Q} &\leq \frac{1}{g}\sum^{n}_{k=1}\binom{n}{k}\Big(\norm{PH^{(k)}P}\,\norm{PP^{(n-k)}Q} + \norm{PH^{(k)}Q}\,\norm{QP^{(n-k)}Q} \\
&\qquad\qquad\qquad\qquad\qquad+ \norm{PP^{(n-k)}P}\,\norm{PH^{(k)}Q} + \norm{PP^{(n-k)}Q}\,\norm{QH^{(k)}Q}\Big) \\
&\leq \frac{1}{g}\sum^{n}_{k=1}\binom{n}{k}Ch^{k-1}\big((k-1)!\big)^\alpha\Big(\norm{PP^{(n-k)}Q} + \norm{QP^{(n-k)}Q} + \norm{PP^{(n-k)}P} + \norm{PP^{(n-k)}Q}\Big) \\
&\leq \frac{C}{g}h^{n-1}\big((n-1)!\big)^\alpha + 2n^\alpha\frac{C}{g}h^{n-2}\big((n-2)!\big)^\alpha p \\
&\qquad\qquad+ \frac{2}{g}\sum^{n-2}_{k=1}\binom{n}{k}^\alpha Ch^{k-1}\big((k-1)!\big)^\alpha\big((n-k)!\big)^\alpha C_{n-k-1}\Big(q(h+p) + p^2\Big)B^{n-k-2} \\
&= (n!)^\alpha\frac{2C}{g}h^{n-2}\Big(\frac{h}{2n^\alpha}+ \frac{p}{(n-1)^\alpha}\Big) + (n!)^\alpha\frac{2C}{g}\Big(q(h+p) + p^2\Big)B^{n-3}\sum_{k=1}^{n-2}\frac{1}{k^\alpha}\Big(\frac{h}{B}\Big)^{k-1}C_{n-k-1} \\
&\leq (n!)^\alpha qh(h+p)B^{n-3} + (n!)^\alpha q\Big(q(h+p) + p^2\Big)B^{n-3}\sum_{k=1}^{n-2}C_{n-k-1} \\
&= (n!)^\alpha qh(h+p)B^{n-3} + (n!)^\alpha q\Big(q(h+p) + p^2\Big)B^{n-3}\sum_{k=1}^{n-2}C_{k} \\
&\leq (n!)^\alpha C_{n-1}qh(h+p)B^{n-3} + (n!)^\alpha q\Big(q(h+p) + p^2\Big)B^{n-3}\sum_{k=0}^{n-2}C_{k}C_{n-2-k} \\
&= (n!)^\alpha C_{n-1}qh(h+p)B^{n-3} + (n!)^\alpha C_{n-1}q\Big(q(h+p) + p^2\Big)B^{n-3} \\
&= (n!)^\alpha C_{n-1}q\Big(h(h+p) + q(h+p) + p^2\Big)B^{n-3} \\
&\leq (n!)^\alpha C_{n-1}q(h+p)\Big(h + q + p\Big)B^{n-3} \\
&\leq (n!)^\alpha C_{n-1}q(h+p)B^{n-2}.
\end{align*}
\end{proof}

\begin{lemma} \label{higherDerivativesTildeLemma}
Let $Y$ be an $s$-dependent bounded operator that is $m$ times continuously differentiable. Suppose $\norm{H^{(k+1)}} \leq Ch^k(k!)^\alpha$ for all $k\leq m$, some $C,\alpha \geq 1$ and $h \geq 0$. Then
\begin{equation}
\norm{\widetilde{Y}^{(m)}} \leq \frac{2}{g}\sum_{j=0}^m(m-j+1)\Big(\frac{m!}{j!}\Big)^\alpha\big(h+q\big)^{m-j}\norm{Y^{(j)}}.
\end{equation}
\end{lemma}
\begin{proof}
Let $\gamma$ be a circle of radius $g/2$ around $\lambda$.
\begin{align*}
\norm{\widetilde{Y}^{(m)}} &= \frac{1}{2\pi}\norm[\Big]{\oint_\gamma \sum_{i+j+k = m}\frac{m!}{i!j!k!}R_H(z)^{(i)}Y^{(j)}R_H(z)^{(k)}\diff{z}} \\
&\leq \frac{2}{g}\sum_{i+j+k = m}\Big(\frac{m!}{j!}\Big)^\alpha\big(h+q\big)^{i+k}\norm{Y^{(j)}} \\
&\leq \frac{2}{g}\sum_{j=0}^m(m-j+1)\Big(\frac{m!}{j!}\Big)^\alpha\big(h+q\big)^{m-j}\norm{Y^{(j)}}.
\end{align*}
\end{proof}

\begin{lemma} \label{normBoundXnLemma}
Take $m,n \in \N$. Suppose $\norm{H^{(k+1)}} \leq Ch^k(k!)^\alpha$, with $C\geq 1$, for all $k\leq m+n$. Set $p = \max\{\norm{P'}, 1\}$, $q = \max\{\frac{2C}{g}, 1\}$ and $B = p + q(1+h)$. Then
\begin{equation*}
\norm{X_{n}^{(m)}} \leq 2\cdot 4^{m+2n}q^{n+1}(h+p)B^{m+n-1}\big((m+n+1)!\big)^\alpha.
\end{equation*}
so long as $m+n \geq 1$. If $m=0=n$, then clearly $\norm{X_0} \leq p$.
\end{lemma}
\begin{proof}
We prove this by induction on $n$, proving the estimate for every $m\geq 0$ at each step. The base case $n=0$ was established above, since $C_m \leq 4^m$.

We calculate
\begin{align}
\norm{\widetilde{X_{n}'}^{(m)}} &\leq \frac{2}{g}\sum_{j=0}^m(m-j+1)\Big(\frac{m!}{j!}\Big)^\alpha\big(h+q\big)^{m-j}\norm{X_n^{(j+1)}} \\
&\leq \frac{2}{g}\sum_{j=0}^m(m-j+1)\Big(\frac{m!}{j!}\Big)^\alpha\big(h+q\big)^{m-j}\Big(2\cdot 4^{j+2n+1}q^{n+1}(h+p)B^{j+n}\big((j+n+2)!\big)^\alpha\Big) \\
&\leq 2\cdot 4^{2n+1}q^{n+2}(h+p)B^{m+n}\sum_{j=0}^m(m!)^\alpha(m-j+1)\Big(\frac{(j+n+2)!}{j!}\Big)^\alpha 4^j \\
&= 2\cdot 4^{m+2(n+1)}q^{n+2}(h+p)B^{m+n}\sum_{j=0}^m(m!)^\alpha(m-j+1)\Big(\frac{(j+n+2)!}{j!}\Big)^\alpha 4^{j-m-1}.
\end{align}
Now we note that
\begin{equation}
\frac{(j+n+2)!}{j!} = \prod_{l=j+1}^{j+n+2}l = \prod_{l=1}^{n+2}(l+j) \leq \prod_{l=1}^{n+2}(l+m) = \frac{(m+n+2)!}{m!},
\end{equation}
so the bound simplifies to
\begin{equation}
\norm{\widetilde{X_{n}'}^{(m)}} \leq 2\cdot 4^{m+2(n+1)}q^{n+2}(h+p)B^{m+n} \big((m+n+2)!\big)^\alpha \sum_{j=0}^m(m-j+1)4^{j-m-1}.
\end{equation}
Now, using $j\leq 2^{j-1}$,
\begin{align}
\sum_{j=0}^m(m-j+1)4^{j-m-1} &= \sum_{j=1}^{m+1}j4^{-j} \leq \frac{1}{2}\sum_{j=1}^{\infty}2^{-j} = \frac{1}{2}.
\end{align}

Plugging this back into the bound gives
\begin{equation}
\norm{\widetilde{X_{n}'}^{(m)}} \leq \big((m+n+2)!\big)^\alpha 4^{m+2n+2}q^{n+2}(h+p)B^{m+n}.
\end{equation}

Using \autoref{higherDerivativesTildeLemma} and $h+q \leq B$,
\begin{align*}
\norm[\Big]{\Big(\widetilde{[H', \widetilde{X}_n]}\Big)^{(m)}} &\leq \frac{2}{g}\sum_{j=0}^m (m-j+1)\Big(\frac{m!}{j!}\Big)^\alpha B^{m-j}\norm[\big]{[H', \widetilde{X}_n]^{(j)}} \\
&\leq \frac{4}{g}\sum_{j=0}^m\sum_{k=0}^j (m-j+1)\Big(\frac{m!}{j!}\Big)^\alpha\binom{j}{k}B^{m-j} \norm{H^{(j-k+1)}}\norm{\widetilde{X}_n^{(k)}} \\
&\leq \frac{4C}{g}\sum_{j=0}^m\sum_{k=0}^j (m-j+1)\Big(\frac{m!}{j!}\Big)^\alpha\big((j-k)!\big)^\alpha\binom{j}{k}B^{m-k}\norm{\widetilde{X}_n^{(k)}} \\
&\leq \frac{4C}{g}\sum_{j=0}^m\sum_{k=0}^j \frac{(m!)^\alpha(m-j+1)}{(k!)^\alpha}B^{m-k}\norm{\widetilde{X}_n^{(k)}} \\
&\leq \frac{8C}{g^2}\sum_{j=0}^m\sum_{k=0}^j\sum_{i=0}^k \frac{(m!)^\alpha(m-j+1)(k-i+1)}{(i!)^\alpha}B^{m-i}\norm{X_n^{(i)}}.
\end{align*}
First suppose $n\neq 0$ or $i \neq 0$. Then the induction hypothesis gives
\begin{align*}
\frac{8C}{g^2}B^{m-i}\norm{X_n^{(i)}} &\leq \frac{16C}{g^2}B^{m-i}\big((i+n+1)!\big)^\alpha 4^{i+2n}q^{n+1}(h+p)B^{i+n-1} \\
&\leq \big((i+n+1)!\big)^\alpha 4^{i+2n+1}q^{n+2}(h+p)B^{m+n}.
\end{align*}
If $n = 0 = i$. Then the same bound holds:
\begin{equation}
\frac{8C}{g^2}B^{m}\norm{P'} \leq 2q^2pB^m \leq \big((i+n+1)!\big)^\alpha 4^{i+2n+1}q^{n+2}(h+p)B^{m+n}.
\end{equation}
Reinserting this into the calculation above gives
\begin{align*}
\norm[\Big]{\Big(\widetilde{[H', \widetilde{X}_n]}\Big)^{(m)}} &\leq q^{n+2}(h+p)B^{m+n}\sum_{j=0}^m\sum_{k=0}^j\sum_{i=0}^k \frac{(m!)^\alpha(m-j+1)(k-i+1)}{(i!)^\alpha}\big((i+n+1)!\big)^\alpha 4^{i+2n+1} \\
&\leq \big((m+n+1)!\big)^\alpha 4^{m+2(n+1)}q^{n+2}(h+p)B^{m+n}\sum_{j=0}^m\sum_{k=0}^j\sum_{i=0}^k (m-j+1)(k-i+1)4^{i-m-1}.
\end{align*}
Now, again using $j\leq 2^{j-1}$,
\begin{align}
\sum_{j=0}^m\sum_{k=0}^j\sum_{i=0}^k (m-j+1)(k-i+1)4^{i-m-1} &= \sum_{a=0}^m\sum_{b=0}^{m-a}\sum_{c=0}^{m-a-b} (a+1)(c+1)4^{-a-b-c-1} \\
&\leq \sum_{a=0}^\infty\sum_{b=0}^\infty\sum_{c=0}^\infty (a+1)(c+1)4^{-a-b-c-1} \\
&\leq \sum_{a=0}^\infty\sum_{b=0}^\infty\sum_{c=0}^\infty 2^{-a-2b-c-2} = \frac{4}{3}.
\end{align}

Combining both terms of $X_{n+1}^{(m)}$ gives
\begin{align}
\norm{X_{n+1}^{(m)}} &\leq 4^{m+2(n+1)}q^{n+2}(h+p)B^{m+n}\big((m+n+2)!\big)^\alpha\Big(1 + \frac{4}{3(m+n+2)^\alpha}\Big) \\
&\leq 2\cdot 4^{m+2(n+1)}q^{n+2}(h+p)B^{m+n}\big((m+n+2)!\big)^\alpha.
\end{align}
\end{proof}

\section{Partial integration lemma}

We first need a lemma from \cite{jansenAdiabaticTheorem}.

\begin{lemma} \label{derivativeOfTwiddle}
Let $X(s)$ be an $s$-dependent operator that is differentiable. Then
\begin{equation}
  (\widetilde{X})' = \widetilde{X'} + (Q-P)\big(P'\widetilde{X} + \widetilde{X}P' + \widetilde{\comtor{H',\widetilde{X}}} - \widetilde{\comtor{P',X}}\big).
\end{equation}
\end{lemma}

Now we are ready to prove the partial integration lemma.

\begin{lemma*}
Let $X$ be an off-diagonal bounded operator that is $s$-dependent and continuously differentiable in norm. Then
\begin{align}
\int_0^1 U^*XU\Omega Q(0)\diff{s} &= \Big[\frac{1}{iT}U^*\widetilde{X}U\Omega Q(0)\Big]_0^1 - \frac{1}{iT}\int_0^1 U^*\big(P'\widetilde{X}\big)U\Omega Q(0)\diff{s} \nonumber\\
&\qquad\qquad - \frac{1}{iT}\int_0^1 U^*\big(\widetilde{X'} - \widetilde{\comtor{H',\widetilde{X}}}\big)U\Omega Q(0)\diff{s}.
\end{align}
\end{lemma*}
\begin{proof}
The calculation is essentially an application of integration by parts, along with the identities detailed in \autoref{sec:tools}.
\begin{align}
\int_0^t U^*XU\Omega Q(0)\diff{s} &= \int_0^1 U^*XQU_A\diff{s} \\
&= \int_0^1 U^*\comtor{P, X}QU_A\diff{s} \\
&= \int_0^1 U^*\comtor{P, X}U\Omega Q(0)\diff{s} \\
&= \int_0^1 U^*\comtor{H, \widetilde{X}}U\Omega Q(0)\diff{s} \\
&= \frac{1}{iT}\int_0^t \big(U^*\widetilde{X}U' + U^{\prime*}\widetilde{X}U\big)\Omega Q(0)\diff{s} \\
&= \frac{1}{iT}\int_0^t \Big(\big(U^*\widetilde{X}U\big)' - U^{*}\widetilde{X}'U\Big)\Omega Q(0)\diff{s} \\
&= \Big[\frac{1}{iT}U^*\widetilde{X}U\Omega Q(0)\Big]_0^1 - \frac{1}{iT}\int_0^t \Big(U^*\widetilde{X}U\Omega' + U^{*}\widetilde{X}'U\Omega \Big)Q(0)\diff{s} \\
&= \Big[\frac{1}{iT}U^*\widetilde{X}U\Omega Q(0)\Big]_0^1 - \frac{1}{iT}\int_0^t U^*\big(\widetilde{X}\comtor{P',P}+\widetilde{X}'\big)U\Omega Q(0)\diff{s} \\
&= \Big[\frac{1}{iT}U^*\widetilde{X}U\Omega Q(0)\Big]_0^1 - \frac{1}{iT}\int_0^t U^*\big(\widetilde{X}' - \widetilde{X}P'\big)U\Omega Q(0)\diff{s} \\
&= \Big[\frac{1}{iT}U^*\widetilde{X}U\Omega Q(0)\Big]_0^1 - \frac{1}{iT}\int_0^t U^*\big(\widetilde{\comtor{P',X}} + P'\widetilde{X}\big)U\Omega Q(0)\diff{s} \nonumber\\
&\qquad\qquad - \frac{1}{iT}\int_0^t U^*\big(\widetilde{X'} - \widetilde{\comtor{H',\widetilde{X}}}\big)U\Omega Q(0)\diff{s}.
\end{align}
This implies the result because the twiddle of a diagonal operator (i.e.\ an operator $Y$ such that $Y = PYP + QYQ$) is zero, and $\comtor{P',X}$ is diagonal.
\end{proof}

\end{document}